\documentclass[onecolumn]{revtex4-2}
\usepackage[
	bookmarks  = false,
	colorlinks = true,
	linkcolor  = blue,
	urlcolor   = blue,
	citecolor  = blue]{hyperref}
\usepackage{amsmath,amssymb,amsthm,bbm}
\usepackage{graphicx,xcolor,orcidlink}

\newcommand{\appsection}[1]{\section{\MakeUppercase{#1}}}
\newtheorem{theorem}{Theorem}
\newtheorem{lemma}{Lemma}

\newtheorem{proposition}{Proposition}
\newtheorem{definition}{Definition}

\DeclareMathOperator{\Tr}{Tr}
\begin{document}
\title{Optimal multiparty quantum data hiding}
\author{Donghoon Ha\,\orcidlink{0000-0002-1698-9584}}
\author{Jeong San Kim\,\orcidlink{0000-0002-0420-8955}}
\email{freddie1@khu.ac.kr}
\affiliation{Department of Applied Mathematics and Institute of Natural Sciences, Kyung Hee University, Yongin 17104, Republic of Korea}
\begin{abstract}
We present optimal multiparty quantum data-hiding schemes that conceal one classical bit among $m$ players.
In these schemes, the hidden bit can be perfectly recovered through a joint measurement involving all the players, whereas any advantage over random guessing can be made arbitrarily small unless they all collaborate.
The proposed schemes are optimal among all $(m,m)$-threshold quantum data-hiding schemes based on discrimination between two orthogonal quantum states; our schemes provide the highest possible degree of concealment for their respective local dimensions.
For the optimality of the proposed schemes, we establish bounds on optimal discrimination between two multiparty quantum states under non-global measurements and show that these bounds can be saturated by the multiparty quantum state ensembles in our constructions.
\end{abstract}
\maketitle

\section{Introduction}\label{sec:int}
Quantum data hiding is a cryptographic protocol that encodes classical information in a multiparty quantum state shared among multiple players \cite{divi2002,bozz2025}.
The encoded data cannot be reliably recovered when the available measurements are restricted to a limited class, such as those implementable by \emph{local operations and classical communication} (LOCC) \cite{chit2014} or by Gaussian LOCC \cite{lami2021,wang2025}.
In contrast, the hidden data can be perfectly recovered when the players collaborate to perform an appropriate joint measurement.
A variety of quantum data-hiding schemes have been developed for different amounts of classical data and different numbers of players \cite{terh2001,egge2002,ha20241,ha20251}.

A central question in quantum data hiding is how well classical information can be hidden, as the hiding performance determines the security of the protocol.
To answer this question, general bounds on the achievable degree of concealment have been established for various classes of measurements, such as separable measurements \cite{matt2009,lami2018}.
Optimal data-hiding schemes are of particular importance because they reveal the fundamental limits of data hiding and provide benchmarks for assessing the performance of other schemes.

Recently, an optimal data-hiding scheme has been established for concealing one classical bit between two players restricted to LOCC measurements \cite{li2026}.
Among all quantum data-hiding schemes based on discrimination between two orthogonal quantum states, this scheme achieves the highest possible degree of concealment for each given local dimension.
However, for more than two players, it remains unclear which quantum data-hiding schemes achieve the highest possible degree of concealment.

Here, we present optimal $(m,m)$-threshold quantum data-hiding schemes for concealing one classical bit among $m$ players.
Each of the proposed schemes achieves the highest possible degree of concealment among all $(m,m)$-threshold quantum data-hiding schemes based on discrimination between two orthogonal quantum states with the same local dimension.
To establish this optimality, we derive bounds on the optimal discrimination between two multiparty quantum states under non-global measurements and demonstrate that the quantum state ensembles used in our constructions saturate these bounds.

This paper is organized as follows.
In Sec.~\ref{ssec:mqsd}, we review the minimum-error discrimination between two quantum states.
In Sec.~\ref{ssec:panm}, we introduce non-global measurements on multiparty quantum systems.
In Sec.~\ref{ssec:odnm}, we establish bounds on the optimal quantum state discrimination under non-global measurements.
In Sec.~\ref{sec:oqdh}, we present two $(m,m)$-threshold quantum data-hiding schemes, one based on a ring network (Sec.~\ref{ssec:dsrc}) and the other on an all-to-all network (Sec.~\ref{ssec:dsac}).
We then show that each scheme is optimal among all $(m,m)$-threshold quantum data-hiding schemes based on discrimination between two orthogonal quantum states with the same local dimension.
In Sec.~\ref{sec:disc}, we summarize our results and discuss possible directions for future research.

\section{Multiparty quantum state discrimination}\label{sec:mdnm}
In this section, we present a framework of multiparty quantum state discrimination for multiparty quantum data hiding. 
In particular, we introduce \emph{non-global measurements} on multiparty quantum systems and provide lower and upper bounds on the maximum success probability for quantum state discrimination under non-global measurements. 

\subsection{Minimum-error discrimination}\label{ssec:mqsd}
For integers $m,D\geqslant 2$, let us consider an $m$-qu$D$it system with complex Hilbert space
\begin{equation}\label{eq:mphs}
\mathcal{H}=(\mathbb{C}^{D})^{\otimes m}.
\end{equation}
Here, we use $D$ rather than $d$ to denote the local dimension, as the corresponding local system will later be decomposed into qu$d$its to construct our data-hiding schemes.
A quantum state is represented by a density operator $\rho$, that is, a positive-semidefinite operator $\rho\succeq0$ acting on $\mathcal{H}$ and satisfying $\Tr\rho=1$.
A measurement is described by a positive operator-valued measure $\{M_{i}\}_{i}$, that is, a set of positive-semidefinite operators $M_{i}\succeq0$ acting on $\mathcal{H}$ and satisfying $\sum_{i}M_{i}=\mathbbm{1}$ where $\mathbbm{1}$ is the identity operator on $\mathcal{H}$. 
When this measurement is performed on a quantum state $\rho$, the measurement outcome corresponding to $M_{i}$ occurs with probability $\Tr(\rho M_{i})$.

Now, let us consider the situation of discriminating $m$-qu$D$it states $\rho_{0}$ and $\rho_{1}$, prepared with probabilities $\eta_0$ and $\eta_1$, respectively, where $\eta_{0}+\eta_{1}=1$.
We describe this situation by the \emph{ensemble}
\begin{equation}\label{eq:ens}
\mathcal{E}=\{\eta_{0},\rho_{0};\eta_{1},\rho_{1}\}.
\end{equation}

To guess the prepared state from the ensemble $\mathcal{E}$ in Eq.~\eqref{eq:ens}, we use a two-outcome measurement 
\begin{equation}\label{eq:dfms}
\mathcal{M}=\{M_{0},M_{1}\}, 
\end{equation}
where the measurement outcome corresponding to $M_{i}$ is interpreted as a guess that the prepared state is $\rho_{i}$ for each $i\in\{0,1\}$.
The \emph{minimum-error discrimination} of $\mathcal{E}$ is to achieve the maximum success probability
\begin{equation}\label{eq:dfpg}
p_{\rm G}(\mathcal{E})=\max_{\mathcal{M}}\sum_{i\in\{0,1\}}\eta_{i}\Tr(\rho_{i}M_{i}),
\end{equation}
where the maximum is taken over all possible measurements.
The maximum success probability $p_{\rm G}(\mathcal{E})$ in Eq.~\eqref{eq:dfpg} has the closed
form \cite{hels1969}
\begin{equation}\label{eq:hels}
p_{\rm G}(\mathcal{E})=\tfrac{1}{2}+\tfrac{1}{2}\Tr|\Lambda_{\mathcal{E}}|
\end{equation}
where $\Tr|\cdot|$ denotes the trace norm and
\begin{equation}\label{eq:lame}
\Lambda_{\mathcal{E}}=\eta_{0}\rho_{0}-\eta_{1}\rho_{1}.
\end{equation}

\subsection{Partitions and non-global measurements}\label{ssec:panm}
In this subsection, we first introduce partitions of the subsystem index set
\begin{equation}\label{eq:ssis}
\mathbb{N}_{m}=\{1,\ldots,m\}
\end{equation}
to specify the LOCC permitted for a given partition.
We then use these partitions to define \emph{non-global measurements} as those implementable by LOCC across some partition into two or more blocks.

For an integer $k$ with $1\leqslant k\leqslant m$, let $\mathbb{X}_k$ denote the set of all \emph{$k$-partitions} of $\mathbb{N}_{m}$, that is,
\begin{equation}\label{eq:dfkp}
\begin{split}
\mathbb{X}_{k}=\big\{\{X_{1},\ldots,X_{k}\}\ \big|\ 
&\mbox{$X_{1},\ldots,X_{k}$ are mutually disjoint nonempty}\\
&\mbox{subsets of $\mathbb{N}_{m}$ satisfying $X_{1}\cup\cdots\cup X_{k}=\mathbb{N}_{m}$}\big\}.
\end{split}
\end{equation}
The set of all partitions of $\mathbb{N}_{m}$ is
\begin{equation}\label{eq:dfap}
\mathbb{X}=\mathbb{X}_{1}\cup\mathbb{X}_{2}\cup\cdots\cup\mathbb{X}_{m}.
\end{equation}
In particular, the \emph{trivial partition}
\begin{equation}\label{eq:dftp}
\mathsf{G}=\{\mathbb{N}_{m}\}
\end{equation}
is the only element of $\mathbb{X}_{1}$.
The remaining partitions form the set
\begin{equation}\label{eq:dfnp}
\mathbb{X}_{1}^{\mathsf{c}}=\mathbb{X}\setminus\mathbb{X}_{1}=\mathbb{X}_{2}\cup\cdots\cup\mathbb{X}_{m}.
\end{equation}

\begin{definition}\label{def:ngmt}
For a partition $\mathsf{X}\in\mathbb{X}$, we say that a measurement is an \emph{$\mathsf{X}$-LOCC measurement} if it can be implemented by LOCC with the subsystems indexed by each block of $\mathsf{X}$ treated as a local system.
We also say that a measurement is a \emph{non-global measurement} if it is an $\mathsf{X}$-LOCC measurement for some $\mathsf{X}\in\mathbb{X}_{1}^{\mathsf{c}}$.
\end{definition}
\noindent
For $\mathsf{X}\in\mathbb{X}$, we denote by $\mathbb{M}_{\mathsf{X}}$ the set of all $\mathsf{X}$-LOCC measurements.
Since the trivial partition $\mathsf{G}$ in Eq.~\eqref{eq:dftp} has a single block containing all subsystems, $\mathbb{M}_{\mathsf{G}}$ consists of all measurements on the entire system. The set of all non-global measurements is
\begin{equation}\label{eq:sngm}
\bigcup_{\mathsf{X}\in\mathbb{X}_{1}^{\mathsf{c}}}\mathbb{M}_{\mathsf{X}}.
\end{equation}

Every partition in $\mathbb{X}_{1}^{\mathsf{c}}$ is finer than some partition in $\mathbb{X}_{2}$ \cite{part}.
By Definition~\ref{def:ngmt}, if $\mathsf{X}\in\mathbb{X}$ is finer than $\mathsf{X}'\in\mathbb{X}$, then $\mathbb{M}_{\mathsf{X}}\subseteq\mathbb{M}_{\mathsf{X}'}$.
Together with $\mathbb{X}_{1}^{\mathsf{c}}\supseteq\mathbb{X}_{2}$, these observations give
\begin{equation}\label{eq:rbmx}
\bigcup_{\mathsf{X}\in\mathbb{X}_{1}^{\mathsf{c}}}\mathbb{M}_{\mathsf{X}}=\bigcup_{\mathsf{X}\in\mathbb{X}_{2}}\mathbb{M}_{\mathsf{X}}.
\end{equation}

\subsection{Optimal state discrimination under non-global measurements}\label{ssec:odnm}
In this subsection, we consider quantum state discrimination under non-global measurements and provide lower and upper bounds on the maximum success probability.
To this end, we first consider optimal state discrimination by LOCC across a fixed partition.

For the ensemble $\mathcal{E}$ in Eq.~\eqref{eq:ens} and a partition $\mathsf{X}\in\mathbb{X}$, let us consider the optimal $\mathsf{X}$-LOCC discrimination, which is to achieve the maximum success probability 
\begin{equation}\label{eq:pxen}
p_{\rm L}(\mathcal{E},\mathsf{X})=\max_{\mathcal{M}\in\mathbb{M}_{\mathsf{X}}}\sum_{i\in\{0,1\}}\eta_{i}\Tr(\rho_{i}M_{i}),
\end{equation}
where the maximum is taken over all possible $\mathsf{X}$-LOCC measurements.
When $\mathsf{X}$ is the trivial partition $\mathsf{G}$ in Eq.~\eqref{eq:dftp}, this reduces to the minimum-error discrimination defined in Eq.~\eqref{eq:dfpg}.

From the definitions of $p_{\rm G}(\mathcal{E})$ and $p_{\rm L}(\mathcal{E},\mathsf{X})$ in Eqs.~\eqref{eq:dfpg} and \eqref{eq:pxen}, respectively, we have
\begin{equation}\label{eq:rtin}
\tfrac{1}{2}\leqslant p_{\rm L}(\mathcal{E},\mathsf{X})
\leqslant p_{\rm G}(\mathcal{E}),
\end{equation}
where the first inequality holds because random guessing can be implemented by an $\mathsf{X}$-LOCC measurement.
The first inequality in \eqref{eq:rtin} holds with equality if and only if $\eta_{0}=\eta_{1}$ and $\rho_{0}=\rho_{1}$ \cite{ha20254}, or equivalently,
\begin{equation}\label{eq:cnrg}
\eta_{0}\rho_{0}=\eta_{1}\rho_{1}.
\end{equation}

For a bipartition $\mathsf{X}\in\mathbb{X}_{2}$, the following proposition provides a lower bound on the maximum success probability $p_{\rm L}(\mathcal{E},\mathsf{X})$ in Eq.~\eqref{eq:pxen} \cite{li2026}.
\begin{proposition}\label{pro:lbpx}
For an $m$-qu$D$it state ensemble $\mathcal{E}=\{\eta_{0},\rho_{0};\eta_{1},\rho_{1}\}$ and a bipartition $\mathsf{X}=\{X_{1},X_{2}\}$, if Eq.~\eqref{eq:cnrg} does not hold, then
\begin{equation}\label{eq:bias}
\frac{p_{\rm G}(\mathcal{E})-\frac{1}{2}}{p_{\rm L}(\mathcal{E},\mathsf{X})-\frac{1}{2}}\leqslant\min\{D^{|X_{1}|},D^{|X_{2}|}\}.
\end{equation}
\end{proposition}

\noindent Thus, the maximum success probability $p_{\rm L}(\mathcal{E},\mathsf{X})$ has the lower bound
\begin{equation}\label{eq:lbpx}
p_{\rm L}(\mathcal{E},\mathsf{X})
\geqslant\frac{1}{2}+\frac{p_{\rm G}(\mathcal{E})-\frac{1}{2}}{\min\{D^{|X_{1}|},D^{|X_{2}|}\}}
=\frac{1}{2}+\frac{\Tr|\Lambda_{\mathcal{E}}|}{2\min\{D^{|X_{1}|},D^{|X_{2}|}\}},
\end{equation}
where the equality follows from Eq.~\eqref{eq:hels}.
Note that Inequality~\eqref{eq:lbpx} holds with equality when Eq.~\eqref{eq:cnrg} holds, since then $p_{\rm L}(\mathcal{E},\mathsf{X})=\frac{1}{2}$ and $\Tr|\Lambda_{\mathcal{E}}|=0$.

To obtain an upper bound on $p_{\rm L}(\mathcal{E},\mathsf{X})$ for $\mathsf{X}\in\mathbb{X}_{2}$, we introduce \emph{partial transposition}.
For an operator $E$ acting on $\mathcal{H}$ defined in Eq.~\eqref{eq:mphs}, let $\Gamma_{\mathsf{X}}(E)$ denote its partial transpose with respect to the bipartition $\mathsf{X}$ \cite{pptp}.
The following proposition establishes the resulting bound \cite{ha20241}.
\begin{proposition}\label{pro:ubpx}
For an $m$-qu$D$it state ensemble $\mathcal{E}=\{\eta_{0},\rho_{0};\eta_{1},\rho_{1}\}$ and a bipartition $\mathsf{X}\in\mathbb{X}_{2}$, we have
\begin{equation}\label{eq:ubpx}
p_{\rm L}(\mathcal{E},\mathsf{X})\leqslant\tfrac{1}{2}+\tfrac{1}{2}\Tr|\Gamma_{\mathsf{X}}(\Lambda_{\mathcal{E}})|,
\end{equation}
where $\Lambda_{\mathcal{E}}$ is defined in Eq.~\eqref{eq:lame}.
\end{proposition}

Now, let us consider the optimal state discrimination of an ensemble $\mathcal{E}=\{\eta_{0},\rho_{0};\eta_{1},\rho_{1}\}$ under non-global measurements, which is to achieve the maximum success probability 
\begin{equation}\label{eq:opnm}
p_{\rm L}(\mathcal{E})=\max\sum_{i\in\{0,1\}}\eta_{i}\Tr(\rho_{i}M_{i})
\end{equation}
over all measurements $\{M_{0},M_{1}\}$ in the set given by Eq.~\eqref{eq:sngm}.
By Eqs.~\eqref{eq:rbmx} and~\eqref{eq:pxen}, the maximum success probability in Eq.~\eqref{eq:opnm} can be written as
\begin{equation}\label{eq:ospn}
p_{\rm L}(\mathcal{E})=\max_{\mathsf{X}\in\mathbb{X}_2}p_{\rm L}(\mathcal{E},\mathsf{X}).
\end{equation}

The following theorem provides lower and upper bounds on the maximum success probability $p_{\rm L}(\mathcal{E})$ in Eq.~\eqref{eq:opnm}.
\begin{theorem}\label{thm:bopn}
For an $m$-qu$D$it state ensemble  $\mathcal{E}=\{\eta_{0},\rho_{0};\eta_{1},\rho_{1}\}$, we have
\begin{equation}\label{eq:odrt}
\frac{1}{2}+\frac{\Tr|\Lambda_{\mathcal{E}}|}{2D}\leqslant 
p_{\rm L}(\mathcal{E})\leqslant
\frac{1}{2}+\frac{1}{2}\max_{\mathsf{X}\in\mathbb{X}_{2}}\Tr|\Gamma_{\mathsf{X}}(\Lambda_{\mathcal{E}})|,
\end{equation}
where $\Lambda_{\mathcal{E}}$ is defined in Eq.~\eqref{eq:lame}.
If $\rho_{0}$ and $\rho_{1}$ are orthogonal, then the lower bound in Inequality~\eqref{eq:odrt} becomes
\begin{equation}\label{eq:oslb}
p_{\rm L}(\mathcal{E})\geqslant\frac{1}{2}+\frac{1}{2D}.
\end{equation}
\end{theorem}
\begin{proof}
For $\mathsf{X}'\in\mathbb{X}_{2}$ with
\begin{equation}\label{eq:dkbx}
\mathsf{X}'=\big\{\{1\},\mathbb{N}_{m}\setminus\{1\}\big\},
\end{equation}
we have
\begin{equation}\label{eq:pxlb}
\max_{\mathsf{X}\in\mathbb{X}_{2}}p_{\rm L}(\mathcal{E},\mathsf{X})
\geqslant p_{\rm L}(\mathcal{E},\mathsf{X}')
\geqslant\frac{1}{2}+\frac{\Tr|\Lambda_{\mathcal{E}}|}{2\min\{D,D^{m-1}\}}
=\frac{1}{2}+\frac{\Tr|\Lambda_{\mathcal{E}}|}{2 D},
\end{equation}
where the second inequality is by Inequality~\eqref{eq:lbpx}.
For $\mathsf{X}''\in\mathbb{X}_{2}$ with
\begin{equation}\label{eq:bppx}
p_{\rm L}(\mathcal{E},\mathsf{X}'')=\max_{\mathsf{X}\in\mathbb{X}_{2}}p_{\rm L}(\mathcal{E},\mathsf{X}),
\end{equation}
we have
\begin{equation}\label{eq:pxub}
\max_{\mathsf{X}\in\mathbb{X}_{2}}p_{\rm L}(\mathcal{E},\mathsf{X})=
p_{\rm L}(\mathcal{E},\mathsf{X}'')\leqslant\frac{1}{2}+\frac{1}{2}\Tr|\Gamma_{\mathsf{X}''}(\Lambda_{\mathcal{E}})|
\leqslant\frac{1}{2}+\frac{1}{2}\max_{\mathsf{X}\in\mathbb{X}_{2}}\Tr|\Gamma_{\mathsf{X}}(\Lambda_{\mathcal{E}})|,
\end{equation}
where the first inequality follows from Proposition~\ref{pro:ubpx}.
Thus, Inequalities~\eqref{eq:pxlb} and \eqref{eq:pxub} together with Eq.~\eqref{eq:ospn} lead us to Inequality~\eqref{eq:odrt}.

If $\rho_{0}$ and $\rho_{1}$ are orthogonal, the operator $\Lambda_{\mathcal{E}}$ defined in Eq.~\eqref{eq:lame} satisfies
\begin{equation}\label{eq:tleo}
\Tr|\Lambda_{\mathcal{E}}|=\eta_{0}+\eta_{1}=1.
\end{equation}
Substituting Eq.~\eqref{eq:tleo} into the lower bound in Inequality~\eqref{eq:odrt} leads us to Inequality~\eqref{eq:oslb}.
\qedhere
\end{proof}

\section{Optimal quantum data hiding}\label{sec:oqdh}
In this section, we present $(m,m)$-threshold data-hiding schemes for concealing one classical bit among $m$ players
\begin{equation}\label{eq:mpya}
A_{1},\ldots,A_{m},
\end{equation}
each of whom holds one qu$D$it of the $m$-qu$D$it system in Eq.~\eqref{eq:mphs}.
An appropriate measurement on the entire system allows the players to recover the hidden bit perfectly, whereas every non-global measurement offers a vanishing advantage over random guessing as the common local dimension $D$ increases.
For each such $D$, our schemes are \emph{optimal} among all $(m,m)$-threshold data-hiding schemes based on discrimination between two orthogonal $m$-qu$D$it states.
Specifically, our schemes minimize the maximum probability of correctly guessing the hidden bit using non-global measurements.

\subsection{Data-hiding scheme on ring network}\label{ssec:dsrc}
In this subsection, we arrange the players in a ring and assign a two-qu$d$it system ($d\geqslant 2$) to each consecutive pair in the cyclic order.
To index these pairs, we define the cyclic successor $k\boxplus1$ of $k\in\mathbb{N}_{m}$ as
\begin{equation}\label{eq:bxps}
k\boxplus 1 =
\begin{cases}
k+1, & k<m,\\
1,   & k=m.
\end{cases}
\end{equation}
For each $k\in\mathbb{N}_{m}$, we denote the two qu$d$its of the system shared by players $A_{k}$ and $A_{k\boxplus 1}$ by
\begin{equation}\label{eq:akzo}
A_{k}^{(0)},~A_{k\boxplus 1}^{(1)},
\end{equation}
respectively; $A_{k}^{(0)}$ is held by player $A_{k}$ and $A_{k\boxplus 1}^{(1)}$ by player $A_{k\boxplus1}$.

\begin{figure}[!tt]
\centerline{\includegraphics{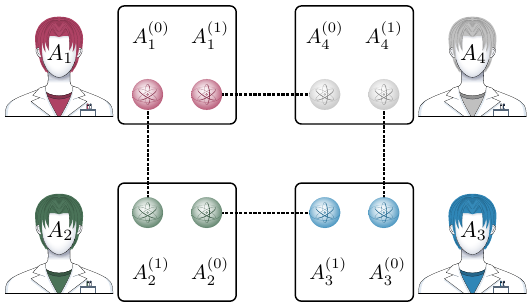}}
\caption{Ring network for $m=4$. For each $k\in\{1,2,3,4\}$, player $A_k$ holds two qu$d$its, denoted by $A_k^{(0)}$ and $A_k^{(1)}$. Players $A_k$ and $A_{k\boxplus1}$ share the two-qu$d$it system $A_k^{(0)}A_{k\boxplus1}^{(1)}$.}\label{fig:ring}
\end{figure}

In this ring network, each player $A_{k}$ holds two qu$d$its
\begin{equation}\label{eq:tqds}
A_{k}^{(0)},~A_{k}^{(1)}
\end{equation}
for $k\in\mathbb{N}_{m}$.
The quantum system held by each player therefore has the local dimension
\begin{equation}\label{eq:dtpw}
D=d^{2}.
\end{equation} 
Figure~\ref{fig:ring} illustrates the ring network for $m=4$.

To carry out the data-hiding scheme on the ring network, the hider uses the orthogonal two-qu$d$it state ensemble 
\begin{equation}\label{eq:wset}
\mathcal{T}_{d}=\{\mu_{0},\tau_{0};\mu_{1},\tau_{1}\},
\end{equation}
where $\tau_{0}$ and $\tau_{1}$ are two-qu$d$it Werner states prepared with probabilities $\mu_{0}$ and $\mu_{1}$, respectively \cite{wern1989}.
Explicitly,
\begin{equation}\label{eq:qdws}
\begin{split}
\mu_{0}=\frac{1}{2}+\frac{1}{2d},&~
\tau_{0}=\frac{I_{d}+F_{d}}{d^{2}+d},\\
\mu_{1}=\frac{1}{2}-\frac{1}{2d},&~
\tau_{1}=\frac{I_{d}-F_{d}}{d^{2}-d}
\end{split}
\end{equation}
where $I_{d}$ and $F_{d}$ denote the identity and flip operators on the two-qu$d$it system, respectively,
\begin{equation}\label{eq:tdif}
I_{d}=\sum_{i,j=0}^{d-1}|ij\rangle\!\langle ij|,~
F_{d}=\sum_{i,j=0}^{d-1}|ij\rangle\!\langle ji|.
\end{equation}
Here, the role of the hider is to conceal one classical bit among the players in such a way that the hidden bit can be perfectly recovered through a joint measurement involving all the players, whereas any advantage over random guessing can be made arbitrarily small unless they all collaborate.

For each $k\in\mathbb{N}_{m}$, the hider independently prepares the state $\tau_{b_{k}}$ from the ensemble $\mathcal{T}_{d}$ with probability $\mu_{b_{k}}$, for $b_{k}\in\{0,1\}$, and sends the first qu$d$it to player $A_{k}$ and the second to player $A_{k\boxplus 1}$.
After state distribution over the ring network, the overall state and its probability are given by
\begin{equation}\label{eq:rbcc}
\rho_{\vec{b}}
=\bigotimes_{k=1}^{m}
\big[\tau_{b_{k}}\big]_{A_{k}^{(0)}A_{k\boxplus 1}^{(1)}},~~
\eta_{\vec{b}}=\prod_{k=1}^{m}\mu_{b_{k}}
\end{equation}
where
\begin{equation}\label{eq:mvcb}
\vec{b}=(b_{1},\ldots,b_{m})\in\{0,1\}^{m}.
\end{equation}
We denote by $y$ the parity of the bit string $\vec{b}$ indexing the prepared state $\rho_{\vec{b}}$, that is,
\begin{equation}\label{eq:bity}
y=\omega_{2}(\vec{b}):=b_{1}\oplus\cdots\oplus b_{m}\in\{0,1\}
\end{equation}
where $\oplus$ denotes addition modulo $2$ and $\omega_2$ denotes the parity function on bit strings.

To conceal a bit $x\in\{0,1\}$, the hider broadcasts the bit
\begin{equation}\label{eq:bitz}
z=x\oplus y\in\{0,1\}
\end{equation}
to all $m$ players.
As the bit $z$ in Eq.~\eqref{eq:bitz} is publicly revealed, guessing the hidden bit $x$ is equivalent to guessing the bit $y$ in Eq.~\eqref{eq:bity}.
Because $y$ is the parity of the string $\vec{b}$ labeling the prepared state $\rho_{\vec{b}}$, guessing $y$ is equivalent to identifying the state prepared from the $m$-qu$D$it ensemble $\mathcal{E}=\{\eta_{0},\rho_{0};\eta_{1},\rho_{1}\}$ with
\begin{equation}\label{eq:encc}
\eta_{i}={\hskip -3mm}\sum_{\substack{\vec{b}\in\{0,1\}^{m}\\ \omega_{2}(\vec{b})=i}}{\hskip -3mm}\eta_{\vec{b}},~~
\rho_{i}=\eta_{i}^{-1}{\hskip -3mm}\sum_{\substack{\vec{b}\in\{0,1\}^{m}\\ \omega_{2}(\vec{b})=i}}{\hskip -3mm}\eta_{\vec{b}}\rho_{\vec{b}},~i\in\{0,1\}.
\end{equation}

Since guessing the hidden bit $x$ is equivalent to identifying the state prepared from the ensemble $\mathcal{E}$ defined in Eq.~\eqref{eq:encc}, the maximum probability of correctly guessing $x$ is therefore the maximum probability of correctly identifying the prepared state  from the ensemble $\mathcal{E}$, that is, $p_{\rm G}(\mathcal{E})$ in Eq.~\eqref{eq:dfpg}.
When only non-global measurements are allowed, the corresponding maximum success probability is therefore $p_{\rm L}(\mathcal{E})$, as defined in Eq.~\eqref{eq:opnm}.

Due to the orthogonality of the states $\tau_{0}$ and $\tau_{1}$ in Eq.~\eqref{eq:qdws}, the players can perfectly discriminate the states $\rho_{0}$ and $\rho_{1}$ in Eq.~\eqref{eq:encc} by performing an appropriate measurement on the entire system.
Thus, we have
\begin{equation}\label{eq:pgon}
p_{\rm G}(\mathcal{E})=1.
\end{equation}
In other words, the players can perfectly recover the hidden bit $x$ by jointly measuring their subsystems.

For the ensemble defined in Eq.~\eqref{eq:encc}, the following theorem provides the maximum success probability for quantum state discrimination under non-global measurements.
The proof of Theorem~\ref{thm:plfs} is given in Appendix~\ref{app:plfs}.
\begin{theorem}\label{thm:plfs}
The $m$-qu$D$it state ensemble  $\mathcal{E}=\{\eta_{0},\rho_{0};\eta_{1},\rho_{1}\}$ defined in Eq.~\eqref{eq:encc} satisfies
\begin{equation}\label{eq:ovpl}
p_{\rm L}(\mathcal{E})=\frac{1}{2}+\frac{1}{2D}=\frac{1}{2}+\frac{1}{2d^{2}},
\end{equation}
where $p_{\rm L}(\mathcal{E})$ is the maximum success probability of discriminating $\rho_{0}$ and $\rho_{1}$ under non-global measurements.
\end{theorem}

Here, we note that the maximum success probability $p_{\rm L}(\mathcal{E})$ in Eq.~\eqref{eq:ovpl} tends to $1/2$ as the local dimension $D$ increases, that is,
\begin{equation}\label{eq:dipl}
\lim_{D\rightarrow\infty}p_{\rm L}(\mathcal{E})=\frac{1}{2}.
\end{equation}
In other words, every non-global measurement offers a vanishing advantage over random guessing as $D$ increases.
As $D=d^{2}$ in Eq.~\eqref{eq:dtpw}, we can make $D$ arbitrarily large by choosing the two-qu$d$it state ensemble $\mathcal{T}_{d}$ in Eq.~\eqref{eq:wset} with a sufficiently large $d$.

For each such local dimension $D$, Theorems~\ref{thm:bopn} and \ref{thm:plfs} establish that the proposed data-hiding scheme is optimal among all $(m,m)$-threshold schemes based on discrimination between two orthogonal $m$-qu$D$it states.
Specifically, this scheme minimizes the maximum probability of correctly guessing the hidden bit $x$ using non-global measurements, that is,
\begin{equation}\label{eq:minp}
p_{\rm L}(\mathcal{E})=\min_{\mathcal{E}'}p_{\rm L}(\mathcal{E}'),
\end{equation}
where the minimum is taken over all possible ensembles $\mathcal{E}'$ of two orthogonal $m$-qu$D$it states.

\subsection{Data-hiding scheme on all-to-all network}\label{ssec:dsac}
In this subsection, we arrange the players of Eq.~\eqref{eq:mpya} in a network where every pair of distinct players shares one two-qu$d$it system ($d\geqslant 2$).
To enumerate these pairs, we define
\begin{equation}\label{eq:dfkm}
\mathbb{K}_{m}
=\big\{(k,k')\in\mathbb{N}_{m}\times\mathbb{N}_{m}\,\big|\, k<k'\big\}.
\end{equation}
For each $(k,k')\in\mathbb{K}_{m}$, we denote the two qu$d$its of the system shared by players $A_{k}$ and $A_{k'}$ by
\begin{equation}\label{eq:akkp}
A_{k}^{(k')},~A_{k'}^{(k)},
\end{equation}
respectively; $A_{k}^{(k')}$ is held by player $A_{k}$ and $A_{k'}^{(k)}$ by player $A_{k'}$.

\begin{figure}[!tt]
\centerline{\includegraphics{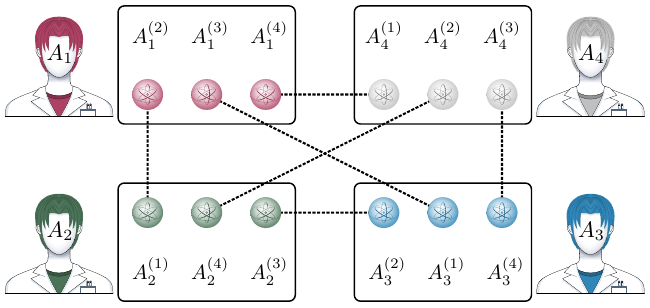}}
\caption{All-to-all network for $m=4$.
For each $k\in\{1,2,3,4\}$, player $A_k$ holds three qu$d$its, denoted by $A_k^{(k')}$, one for each $k'\in\{1,2,3,4\}\setminus\{k\}$.
For each $k,k'\in\{1,2,3,4\}$ with $k<k'$, players $A_k$ and $A_{k'}$ share the two-qu$d$it system $A_k^{(k')}A_{k'}^{(k)}$.}\label{fig:all}
\end{figure}

In this all-to-all network, each player $A_{k}$ holds the $m-1$ qu$d$its forming the set
\begin{equation}\label{eq:aqds}
\big\{A_{k}^{(k')}\,\big|\, k'\in\mathbb{N}_{m}\setminus\{k\}\big\}
\end{equation}
for $k\in\mathbb{N}_{m}$.
The quantum system held by each player therefore has the local dimension
\begin{equation}\label{eq:dtmm}
D=d^{m-1}.
\end{equation}
Figure~\ref{fig:all} illustrates the all-to-all network for $m=4$.

For each $(k,k')\in\mathbb{K}_{m}$, the hider independently prepares the state $\tau_{b_{k,k'}}$ from the ensemble $\mathcal{T}_{d}$ in Eq.~\eqref{eq:wset} with probability $\mu_{b_{k,k'}}$, for $b_{k,k'}\in\{0,1\}$, and sends the first qu$d$it to player $A_{k}$ and the second to player $A_{k'}$.
After state distribution over the all-to-all network, the overall state and its probability are given by
\begin{equation}\label{eq:rbcd}
\tilde{\rho}_{\vec{b}}
={\hskip -4mm}\bigotimes_{(k,k')\in\mathbb{K}_{m}}{\hskip -4mm}
\big[\tau_{b_{k,k'}}\big]_{A_{k}^{(k')}A_{k'}^{(k)}},~~
\tilde{\eta}_{\vec{b}}={\hskip -4mm}\prod_{(k,k')\in\mathbb{K}_{m}}{\hskip -4mm}\mu_{b_{k,k'}}
\end{equation}
where
\begin{equation}\label{eq:mvcc}
\vec{b}=(b_{1,2},\ldots,b_{m-1,m})\in\{0,1\}^{|\mathbb{K}_{m}|}.
\end{equation}
Similarly to the data-hiding scheme in Sec.~\ref{ssec:dsrc}, we denote by $y$ the parity of the bit string $\vec{b}$ indexing the prepared state $\tilde{\rho}_{\vec{b}}$, that is,
\begin{equation}\label{eq:bitw}
y=\omega_{2}(\vec{b})={\hskip -3mm}\bigoplus_{(k,k')\in\mathbb{K}_{m}}{\hskip -3mm}b_{k,k'}\in\{0,1\},
\end{equation}
where $\oplus$ denotes addition modulo $2$ and $\omega_{2}$ denotes the parity function defined in Eq.~\eqref{eq:bity}.

To conceal a bit $x\in\{0,1\}$, the hider broadcasts the bit $z=x\oplus y$ in Eq.~\eqref{eq:bitz} to all $m$ players.
As $z$ is publicly known, guessing the hidden bit $x$ is equivalent to guessing the bit $y$ in Eq.~\eqref{eq:bitw}.
Since $y$ is the parity of the string $\vec{b}$ labeling the prepared state $\tilde{\rho}_{\vec{b}}$, guessing $y$ is equivalent to identifying the state prepared from the ensemble $\mathcal{E}=\{\eta_{0},\rho_{0};\eta_{1},\rho_{1}\}$ with
\begin{equation}\label{eq:encd}
\eta_{i}={\hskip -4mm}\sum_{\substack{\vec{b}\in\{0,1\}^{|\mathbb{K}_{m}|}\\ \omega_{2}(\vec{b})=i}}{\hskip -4mm}\tilde{\eta}_{\vec{b}},~~
\rho_{i}=\eta_{i}^{-1}{\hskip -4mm}\sum_{\substack{\vec{b}\in\{0,1\}^{|\mathbb{K}_{m}|}\\ \omega_{2}(\vec{b})=i}}{\hskip -4mm}\tilde{\eta}_{\vec{b}}\tilde{\rho}_{\vec{b}},~i\in\{0,1\}.
\end{equation}

Because guessing the hidden bit $x$ is equivalent to identifying the state prepared from the ensemble $\mathcal{E}$ defined in Eq.~\eqref{eq:encd}, the maximum probability of correctly guessing $x$ is therefore the maximum probability of correctly identifying the prepared state  from the ensemble $\mathcal{E}$, that is, $p_{\rm G}(\mathcal{E})$ in Eq.~\eqref{eq:dfpg}.
When the available measurements are limited to non-global measurements, the corresponding maximum success probability is therefore $p_{\rm L}(\mathcal{E})$, as defined in Eq.~\eqref{eq:opnm}.

The orthogonality of $\tau_{0}$ and $\tau_{1}$ in Eq.~\eqref{eq:qdws} implies that the players can perfectly discriminate the states $\rho_{0}$ and $\rho_{1}$ in Eq.~\eqref{eq:encd} by performing an appropriate measurement on the entire system.
Thus, the identity $p_{\rm G}(\mathcal{E})=1$ in Eq.~\eqref{eq:pgon} holds.
In other words, the players can perfectly recover the hidden bit $x$ by jointly measuring their subsystems.

For the ensemble defined in Eq.~\eqref{eq:encd}, the following theorem provides the maximum success probability for quantum state discrimination under non-global measurements.
The proof of Theorem~\ref{thm:dsac} is given in Appendix~\ref{app:dsac}.
\begin{theorem}\label{thm:dsac}
The $m$-qu$D$it state ensemble $\mathcal{E}=\{\eta_{0},\rho_{0};\eta_{1},\rho_{1}\}$ defined in Eq.~\eqref{eq:encd} satisfies 
\begin{equation}\label{eq:opls}
p_{\rm L}(\mathcal{E})=\frac{1}{2}+\frac{1}{2D}=\frac{1}{2}+\frac{1}{2d^{m-1}},
\end{equation}
where $p_{\rm L}(\mathcal{E})$ is the maximum success probability of discriminating $\rho_{0}$ and $\rho_{1}$ under non-global measurements.
\end{theorem}

Here, we note that the maximum success probability $p_{\rm L}(\mathcal{E})$ in Eq.~\eqref{eq:opls} approaches $1/2$ as the local dimension $D$ increases, that is, Eq.~\eqref{eq:dipl}.
In other words, every non-global measurement offers a vanishing advantage over random guessing as $D$ increases.
As $D=d^{m-1}$ in Eq.~\eqref{eq:dtmm}, we can make $D$ arbitrarily large by choosing the two-qu$d$it state ensemble $\mathcal{T}_{d}$ in Eq.~\eqref{eq:wset} with a sufficiently large $d$.

For each such local dimension $D$, Theorems~\ref{thm:bopn} and \ref{thm:dsac} establish that the proposed data-hiding scheme is optimal among all $(m,m)$-threshold schemes based on discrimination between two orthogonal $m$-qu$D$it states.
Specifically, this scheme minimizes the maximum probability of correctly guessing the hidden bit $x$ using non-global measurements, that is, Eq.~\eqref{eq:minp}.

\section{Discussion}\label{sec:disc}
We have considered multiparty quantum state discrimination and presented two optimal quantum data-hiding schemes based on ring and all-to-all networks for concealing one classical bit among $m$ players.
In the proposed schemes, the hidden bit can be perfectly recovered through a joint measurement involving all the players, whereas any advantage over random guessing can be made arbitrarily small unless they all collaborate.
These schemes are optimal among all $(m,m)$-threshold quantum data-hiding schemes based on discrimination between two orthogonal $m$-qu$D$it states; our schemes provide the highest possible degree of concealment for their respective local dimensions $D$.
To establish the optimality of our schemes, we have provided bounds on optimal discrimination between two $m$-qu$D$it states under non-global measurements (Theorem~\ref{thm:bopn}) and shown that these bounds can be saturated by the $m$-qu$D$it state ensembles in our constructions (Theorems~\ref{thm:plfs} and \ref{thm:dsac}).

A notable feature of the proposed data-hiding schemes is that they can be implemented using only a low-dimensional Werner state ensemble, such as a two-qubit Werner state ensemble.
For any integer $d_0\geqslant 2$ and any positive integer $L$, the two-qu$d$it Werner state ensemble $\mathcal{T}_d$ defined in Eq.~\eqref{eq:wset} for $d=d_0^L$ can be constructed from the two-qu$d_0$it Werner state ensemble $\mathcal{T}_{d_0}$.
Specifically, $\mathcal{T}_d=\mathcal{T}_{d_0}^{(L)}$, where $\mathcal{T}_{d_0}^{(L)}$ is obtained by grouping sequences of $L$ independently prepared states from $\mathcal{T}_{d_0}$ according to their parity \cite{ha20241}.
The details of this construction are given in Appendix~\ref{app:wcst}.
In our schemes, the degree of concealment increases with $d$.
By fixing a small $d_0$ and increasing the sequence length $L$, we can therefore achieve an arbitrarily high degree of concealment without directly preparing high-dimensional Werner states.

Another notable feature of the proposed schemes is that they realize optimal $(m,m)$-threshold quantum data hiding with different network structures for $m\geqslant 4$.
Moreover, the quantum state ensembles used in the two constructions, given in Eqs.~\eqref{eq:encc} and \eqref{eq:encd}, are distinct even when the local dimension $D$ is the same in both schemes.
See Appendix~\ref{app:dist} for details.
Our results therefore demonstrate the nonuniqueness of optimal $(m,m)$-threshold quantum data-hiding schemes with four or more players in terms of both their network structures and their underlying state ensembles.

For $m=2,3$, however, the quantum state ensembles used in the two constructions are identical up to a relabeling of the subsystems when the local dimension $D$ is the same in both schemes.
For $m=3$, even the network structures coincide.
For $m=2$, the all-to-all network directly uses the Werner state ensemble $\mathcal{T}_{D}$ in Eq.~\eqref{eq:wset}, whereas the ring network uses the ensemble $\mathcal{T}_{\sqrt{D}}^{(2)}$ in Eq.~\eqref{eq:wcpe} with $d_{0}=\sqrt{D}$ and $L=2$.
Applying the result in Appendix~\ref{app:wcst} to this case, we obtain $\mathcal{T}_{\sqrt{D}}^{(2)}=\mathcal{T}_{D}$.
Therefore, both constructions lead to the same ensemble $\mathcal{E}=\mathcal{T}_{D}$.
This raises the question of whether optimal $(m,m)$-threshold quantum data hiding with two or three players can also be realized using distinct quantum state ensembles for the same local dimension.

As both of the proposed schemes are constructed using Werner state ensembles, another direction for future research is to investigate whether optimal $(m,m)$-threshold quantum data-hiding schemes can be constructed without using such ensembles.
It would also be interesting to extend our results to optimal $(k,m)$-threshold quantum data-hiding schemes with $2\leqslant k<m$, where the hidden data can be perfectly recovered when at least $k$ players collaborate through joint measurements.

\section*{Acknowledgments}
This work was supported by the Institute for Information \& Communications Technology Planning \& Evaluation(IITP) grant funded by the Korean government(MSIP)(Grant No. RS-2025-02304540). JSK was supported by Creation of the Quantum Information Science R\&D Ecosystem(Grant No. RS-2023-NR068116) through the National Research Foundation of Korea(NRF) funded by the Korean government(Ministry of Science and ICT).

\appendix
\appsection{Proof of Theorem~\ref{thm:plfs}}\label{app:plfs}
In this appendix, we prove Theorem~\ref{thm:plfs}.
For this purpose, we consider the $m$-qu$D$it state ensemble $\mathcal{E}=\{\eta_{0},\rho_{0};\eta_{1},\rho_{1}\}$ defined in Eq.~\eqref{eq:encc}.
As the states $\rho_{0}$ and $\rho_{1}$ are orthogonal, Theorem~\ref{thm:bopn} gives
\begin{equation}\label{eq:mxtd}
\frac{1}{2}+\frac{1}{2D}
\leqslant p_{\rm L}(\mathcal{E})
\leqslant\frac{1}{2}+\frac{1}{2}
\max_{\mathsf{X}\in\mathbb{X}_{2}}
\Tr|\Gamma_{\mathsf{X}}(\Lambda_{\mathcal{E}})|.
\end{equation}
It therefore suffices to show that the upper and lower bounds in Eq.~\eqref{eq:mxtd} coincide.

We first define $\mathcal{F}$ as the tensor product of the flip operators acting on the two-qu$d$it systems shared by consecutive pairs of players in the ring network,
\begin{equation}\label{eq:frng}
\mathcal{F}
=\bigotimes_{k=1}^{m}
\big[F_{d}\big]_{A_{k}^{(0)}A_{k\boxplus 1}^{(1)}},
\end{equation}
where $k\boxplus 1$ and $F_{d}$ are defined in Eqs.~\eqref{eq:bxps} and \eqref{eq:tdif}, respectively.
The following lemma shows that the operator $\Lambda_{\mathcal{E}}$ in Eq.~\eqref{eq:lame} is proportional to $\mathcal{F}$.
\begin{lemma}\label{lem:lefc}
For the $m$-qu$D$it state ensemble $\mathcal{E}=\{\eta_{0},\rho_{0};\eta_{1},\rho_{1}\}$ defined in Eq.~\eqref{eq:encc}, we have
\begin{equation}\label{eq:lefc}
\Lambda_{\mathcal{E}}=\frac{\mathcal{F}}{D^{m}},
\end{equation}
where $\Lambda_{\mathcal{E}}$ and $\mathcal{F}$ are defined in Eqs.~\eqref{eq:lame} and \eqref{eq:frng}, respectively.
\end{lemma}
\begin{proof}[Proof of Lemma~\ref{lem:lefc}]
By the definition of $\Lambda_{\mathcal{E}}$, we have
\begin{equation}\label{eq:lfde}
\begin{split}
\Lambda_{\mathcal{E}}
&=\sum_{\vec{b}\in\{0,1\}^{m}}
(-1)^{\omega_{2}(\vec{b})}
\eta_{\vec{b}}\rho_{\vec{b}}\\
&=\sum_{\vec{b}\in\{0,1\}^{m}}
\bigotimes_{k=1}^{m}
\big[(-1)^{b_{k}}\mu_{b_{k}}\tau_{b_{k}}\big]_{A_{k}^{(0)}A_{k\boxplus 1}^{(1)}}\\
&=\bigotimes_{k=1}^{m}
\left(
\sum_{b_{k}\in\{0,1\}}
\big[(-1)^{b_{k}}\mu_{b_{k}}\tau_{b_{k}}\big]_{A_{k}^{(0)}A_{k\boxplus 1}^{(1)}}
\right)\\
&=\bigotimes_{k=1}^{m}
\big[\mu_{0}\tau_{0}-\mu_{1}\tau_{1}\big]_{A_{k}^{(0)}A_{k\boxplus 1}^{(1)}}\\
&=\frac{1}{d^{2m}}\bigotimes_{k=1}^{m}
\big[F_{d}\big]_{A_{k}^{(0)}A_{k\boxplus 1}^{(1)}}
=\frac{\mathcal{F}}{D^{m}},
\end{split}
\end{equation}
where the first equality follows from Eq.~\eqref{eq:encc}, the third from the multilinearity of the tensor product, the fifth from Eq.~\eqref{eq:qdws}, and the last from Eqs.~\eqref{eq:frng} and \eqref{eq:dtpw}.
For the second equality in Eq.~\eqref{eq:lfde}, we substitute the product expressions in Eq.~\eqref{eq:rbcc} and use Eq.~\eqref{eq:bity} to write
\begin{equation}\label{eq:mooo}
(-1)^{\omega_{2}(\vec{b})}=\prod_{k=1}^{m}(-1)^{b_{k}}
\end{equation}
for each bit string $\vec{b}=(b_{1},\ldots,b_{m})\in\{0,1\}^{m}$.
\qedhere
\end{proof}

Using Lemma~\ref{lem:lefc}, we establish the following result on the trace norm of the partial transpose of $\Lambda_{\mathcal{E}}$ with respect to any bipartition $\mathsf{X}\in\mathbb{X}_{2}$ and its maximum over all such bipartitions.
\begin{lemma}\label{lem:tnfo}
For the $m$-qu$D$it state ensemble $\mathcal{E}$ defined in Eq.~\eqref{eq:encc} and any bipartition $\mathsf{X}=\{X_{1},X_{2}\}$, we have
\begin{equation}\label{eq:flfr}
\Tr|\Gamma_{\mathsf{X}}(\Lambda_{\mathcal{E}})|
=\frac{1}{D^{(m-|S_{1}|-|S_{2}|)/2}}
\end{equation}
where each $S_{i}$ denotes the set of indices $k\in\mathbb{N}_{m}$ for which both $k$ and $k\boxplus 1$ belong to $X_{i}$, that is,
\begin{equation}\label{eq:inxs}
S_{i}=\{k\in\mathbb{N}_{m}\mid k\in X_{i},~k\boxplus 1\in X_{i}\},
\end{equation}
for $i\in\{1,2\}$.
Moreover, we have
\begin{equation}\label{eq:tnfo}
\max_{\mathsf{X}'\in\mathbb{X}_{2}}
\Tr|\Gamma_{\mathsf{X}'}(\Lambda_{\mathcal{E}})|
=\frac{1}{D}.
\end{equation}
\end{lemma}
By Eq.~\eqref{eq:tnfo} of Lemma~\ref{lem:tnfo}, the upper and lower bounds in Eq.~\eqref{eq:mxtd} coincide.
The first equality in Eq.~\eqref{eq:ovpl} therefore holds, and the second equality follows from Eq.~\eqref{eq:dtpw}.
This completes the proof of Theorem~\ref{thm:plfs}.

\begin{proof}[Proof of Lemma~\ref{lem:tnfo}]
We first establish Eqs.~\eqref{eq:flfr} and \eqref{eq:tnfo} using the relations
\begin{subequations}\label{eq:flms}
\begin{align}
S_{1}\cap S_{2}&=\varnothing,\label{eq:scsf}\\
|S_{1}|+|S_{2}|&\leqslant m-2,\label{eq:sslq}\\
\Tr\left|\Gamma_{\mathsf{X}}\!\left(
\big[F_{d}\big]_{A_{k}^{(0)}A_{k\boxplus 1}^{(1)}}
\right)\right|
&=
\begin{cases}
d^{2}, & k\in S_{1}\cup S_{2},\\
d, & k\notin S_{1}\cup S_{2},
\end{cases}
\label{eq:tngx}
\end{align}
\end{subequations}
which we prove below.
Here, Eq.~\eqref{eq:tngx} holds for all $k\in\mathbb{N}_{m}$.

Equation~\eqref{eq:flfr} is derived as follows:
\begin{equation}\label{eq:trin}
\begin{split}
\Tr|\Gamma_{\mathsf{X}}(\Lambda_{\mathcal{E}})|
&=\frac{1}{D^{m}}\Tr|\Gamma_{\mathsf{X}}(\mathcal{F})|\\
&=\frac{1}{D^{m}}\prod_{k=1}^{m}\Tr\left|
\Gamma_{\mathsf{X}}\!\left(
\big[F_{d}\big]_{A_{k}^{(0)}A_{k\boxplus 1}^{(1)}}
\right)\right|\\
&=\frac{1}{D^{m}}(d^{2})^{|S_{1}\cup S_{2}|}
\,d^{m-|S_{1}\cup S_{2}|}\\
&=\frac{1}{D^{(m-|S_{1}\cup S_{2}|)/2}}\\
&=\frac{1}{D^{(m-|S_{1}|-|S_{2}|)/2}},
\end{split}
\end{equation}
where the first equality follows from Lemma~\ref{lem:lefc}, the third from Eq.~\eqref{eq:tngx}, the fourth from Eq.~\eqref{eq:dtpw}, and the last from Eq.~\eqref{eq:scsf}.
The second equality in Eq.~\eqref{eq:trin} holds because the partial transpose acts separately on each tensor factor in Eq.~\eqref{eq:frng} and the trace norm is multiplicative under tensor products.

To establish Eq.~\eqref{eq:tnfo}, we note that
\begin{equation}\label{eq:flsr}
\Tr|\Gamma_{\mathsf{X}}(\Lambda_{\mathcal{E}})|
=\frac{1}{D^{(m-|S_{1}|-|S_{2}|)/2}}
\leqslant\frac{1}{D},
\end{equation}
where the equality follows from Eq.~\eqref{eq:trin} and the inequality from Inequality~\eqref{eq:sslq}.
The upper bound in Eq.~\eqref{eq:flsr} holds for every bipartition because $\mathsf{X}\in\mathbb{X}_{2}$ was chosen arbitrarily in its derivation.

For the bipartition $\mathsf{X}=\{X_{1},X_{2}\}$ with
\begin{equation}\label{eq:xxfe}
X_{1}=\{1\},~X_{2}=\{2,\ldots,m\},
\end{equation}
it follows from the definitions of $S_{1}$ and $S_{2}$ that
\begin{equation}\label{eq:ssfc}
|S_{1}|=0,~|S_{2}|=m-2.
\end{equation}
By Eq.~\eqref{eq:ssfc}, this bipartition saturates the upper bound in Eq.~\eqref{eq:flsr}, which establishes Eq.~\eqref{eq:tnfo}.
\qedhere
\end{proof}
The following establish the validity of Eq.~\eqref{eq:flms} used in the proof of Lemma~\ref{lem:tnfo} above.
\begin{proof}[Proof of Eq.~\eqref{eq:scsf} and Inequality~\eqref{eq:sslq}]
For each $i\in\{1,2\}$, Eq.~\eqref{eq:inxs} implies that $S_{i}\subseteq X_{i}$, with equality if and only if $X_{i}$ is closed under the cyclic shift $k\mapsto k\boxplus 1$.
No nonempty proper subset of $\mathbb{N}_{m}$ is closed under this shift because repeatedly applying it to any element of the subset eventually reaches every index in $\mathbb{N}_{m}$.
As each $X_{i}$ is a nonempty proper subset of $\mathbb{N}_{m}$, we have
\begin{equation}\label{eq:ssbx}
S_{i}\subsetneq X_{i}.
\end{equation}

By the definition of the bipartition $\mathsf{X}=\{X_{1},X_{2}\}$, we also have
\begin{subequations}\label{eq:caup}
\begin{align}
X_{1}\cap X_{2}&=\varnothing,\label{eq:xcap}\\
X_{1}\cup X_{2}&=\mathbb{N}_{m}.\label{eq:xcup}
\end{align}
\end{subequations}
Thus, Eqs.~\eqref{eq:ssbx} and \eqref{eq:xcap} imply Eq.~\eqref{eq:scsf}.
Moreover, Inequality~\eqref{eq:sslq} holds because
\begin{equation}\label{eq:pslq}
|S_{1}|+|S_{2}|
\leqslant (|X_{1}|-1)+(|X_{2}|-1)=m-2,
\end{equation}
where the inequality holds by Eq.~\eqref{eq:ssbx} and the equality follows from Eq.~\eqref{eq:caup}.
\qedhere
\end{proof}
\begin{proof}[Proof of Eq.~\eqref{eq:tngx}]
For each $k\in\mathbb{N}_{m}$, Eq.~\eqref{eq:inxs} implies that $k\in S_{1}\cup S_{2}$ if and only if $k$ and $k\boxplus 1$ belong to the same block of $\mathsf{X}$.
If $k\in S_{1}\cup S_{2}$, then $\Gamma_{\mathsf{X}}$ transposes either both qu$d$its of $A_{k}^{(0)}A_{k\boxplus 1}^{(1)}$ or neither, leaving the flip operator $F_{d}$ in Eq.~\eqref{eq:tdif} unchanged.
If $k\notin S_{1}\cup S_{2}$, then $\Gamma_{\mathsf{X}}$ transposes exactly one of the two qu$d$its.
Thus, we have
\begin{equation}\label{eq:gxfa}
\Gamma_{\mathsf{X}}\!\left(
\big[F_{d}\big]_{A_{k}^{(0)}A_{k\boxplus 1}^{(1)}}
\right)
=
\begin{cases}
\big[F_{d}\big]_{A_{k}^{(0)}A_{k\boxplus 1}^{(1)}},
& k\in S_{1}\cup S_{2},\\
d\big[\Phi_{d}\big]_{A_{k}^{(0)}A_{k\boxplus 1}^{(1)}},
& k\notin S_{1}\cup S_{2},
\end{cases}
\end{equation}
for all $k\in\mathbb{N}_{m}$, where $\Phi_{d}$ is the two-qu$d$it maximally entangled state
\begin{equation}\label{eq:phi}
\Phi_{d}=\frac{1}{d}\sum_{i,j=0}^{d-1}|ii\rangle\!\langle jj|.
\end{equation}
Taking the trace norm of both sides of Eq.~\eqref{eq:gxfa} gives Eq.~\eqref{eq:tngx} because $F_{d}$ is unitary on a $d^{2}$-dimensional space and $\Phi_{d}$ has unit trace norm.
\qedhere
\end{proof}

\appsection{Proof of Theorem~\ref{thm:dsac}}\label{app:dsac}
In this appendix, we prove Theorem~\ref{thm:dsac}.
For this purpose, we consider the $m$-qu$D$it state ensemble $\mathcal{E}=\{\eta_{0},\rho_{0};\eta_{1},\rho_{1}\}$ defined in Eq.~\eqref{eq:encd}.
As the states $\rho_{0}$ and $\rho_{1}$ are orthogonal, Theorem~\ref{thm:bopn} gives
\begin{equation}\label{eq:mxtb}
\frac{1}{2}+\frac{1}{2D}
\leqslant p_{\rm L}(\mathcal{E})
\leqslant\frac{1}{2}+\frac{1}{2}
\max_{\mathsf{X}\in\mathbb{X}_{2}}
\Tr|\Gamma_{\mathsf{X}}(\Lambda_{\mathcal{E}})|.
\end{equation}
It therefore suffices to show that the upper and lower bounds in Eq.~\eqref{eq:mxtb} coincide.

We first define $\tilde{\mathcal{F}}$ as the tensor product of the flip operators acting on the two-qu$d$it systems shared by all pairs of players in the all-to-all network,
\begin{equation}\label{eq:fbng}
\tilde{\mathcal{F}}
={\hskip -3mm}\bigotimes_{(k,k')\in\mathbb{K}_{m}}{\hskip -3mm}
\big[F_{d}\big]_{A_{k}^{(k')}A_{k'}^{(k)}},
\end{equation}
where $F_{d}$ and $\mathbb{K}_{m}$ are defined in Eqs.~\eqref{eq:tdif} and \eqref{eq:dfkm}, respectively.
The following lemma shows that the operator $\Lambda_{\mathcal{E}}$ in Eq.~\eqref{eq:lame} is proportional to $\tilde{\mathcal{F}}$.
\begin{lemma}\label{lem:lefb}
For the $m$-qu$D$it state ensemble $\mathcal{E}=\{\eta_{0},\rho_{0};\eta_{1},\rho_{1}\}$ defined in Eq.~\eqref{eq:encd}, we have
\begin{equation}\label{eq:lefb}
\Lambda_{\mathcal{E}}=\frac{\tilde{\mathcal{F}}}{D^{m}},
\end{equation}
where $\Lambda_{\mathcal{E}}$ and $\tilde{\mathcal{F}}$ are defined in Eqs.~\eqref{eq:lame} and \eqref{eq:fbng}, respectively.
\end{lemma}
\begin{proof}[Proof of Lemma~\ref{lem:lefb}]
By the definition of $\Lambda_{\mathcal{E}}$, we have
\begin{equation}\label{eq:lfdb}
\begin{split}
\Lambda_{\mathcal{E}}
&=\sum_{\vec{b}\in\{0,1\}^{|\mathbb{K}_{m}|}}
(-1)^{\omega_{2}(\vec{b})}
\tilde{\eta}_{\vec{b}}\tilde{\rho}_{\vec{b}}\\
&=\sum_{\vec{b}\in\{0,1\}^{|\mathbb{K}_{m}|}}
\bigotimes_{(k,k')\in\mathbb{K}_{m}}
\big[(-1)^{b_{k,k'}}\mu_{b_{k,k'}}\tau_{b_{k,k'}}\big]_{A_{k}^{(k')}A_{k'}^{(k)}}\\
&=\bigotimes_{(k,k')\in\mathbb{K}_{m}}
\left(
\sum_{b_{k,k'}\in\{0,1\}}
\big[(-1)^{b_{k,k'}}\mu_{b_{k,k'}}\tau_{b_{k,k'}}\big]_{A_{k}^{(k')}A_{k'}^{(k)}}
\right)\\
&=\bigotimes_{(k,k')\in\mathbb{K}_{m}}
\big[\mu_{0}\tau_{0}-\mu_{1}\tau_{1}\big]_{A_{k}^{(k')}A_{k'}^{(k)}}\\
&=\frac{1}{d^{2|\mathbb{K}_{m}|}}
\bigotimes_{(k,k')\in\mathbb{K}_{m}}
\big[F_{d}\big]_{A_{k}^{(k')}A_{k'}^{(k)}}
=\frac{\tilde{\mathcal{F}}}{D^{m}},
\end{split}
\end{equation}
where the first equality follows from Eq.~\eqref{eq:encd}, the third from the multilinearity of the tensor product, the fifth from Eq.~\eqref{eq:qdws}, and the last from Eqs.~\eqref{eq:fbng} and \eqref{eq:dtmm} and the fact that
\begin{equation}\label{eq:avkm}
|\mathbb{K}_{m}|=\binom{m}{2}=\frac{m(m-1)}{2}.
\end{equation}
For the second equality in Eq.~\eqref{eq:lfdb}, we substitute the product expressions in Eq.~\eqref{eq:rbcd} and use Eq.~\eqref{eq:bitw} to write
\begin{equation}\label{eq:moob}
(-1)^{\omega_{2}(\vec{b})}
={\hskip -3mm}\prod_{(k,k')\in\mathbb{K}_{m}}{\hskip -3mm}(-1)^{b_{k,k'}}
\end{equation}
for each bit string $\vec{b}=(b_{k,k'})_{(k,k')\in\mathbb{K}_{m}}\in\{0,1\}^{|\mathbb{K}_{m}|}$.
\qedhere
\end{proof}

Using Lemma~\ref{lem:lefb}, we establish the following result on the trace norm of the partial transpose of $\Lambda_{\mathcal{E}}$ with respect to any bipartition $\mathsf{X}\in\mathbb{X}_{2}$ and its maximum over all such bipartitions.
\begin{lemma}\label{lem:tnfb}
For the $m$-qu$D$it state ensemble $\mathcal{E}$ defined in Eq.~\eqref{eq:encd} and any bipartition $\mathsf{X}=\{X_{1},X_{2}\}$, we have
\begin{equation}\label{eq:slfr}
\Tr|\Gamma_{\mathsf{X}}(\Lambda_{\mathcal{E}})|
=\frac{1}{D^{(|\mathbb{K}_{m}|-|\tilde{S}_{1}\cup\tilde{S}_{2}|)/(m-1)}}
\end{equation}
where each $\tilde{S}_{i}$ denotes the set of index pairs $(k,k')\in\mathbb{K}_{m}$ for which both $k$ and $k'$ belong to $X_{i}$, that is,
\begin{equation}\label{eq:apls}
\tilde{S}_{i}=\{(k,k')\in\mathbb{K}_{m}\mid k,k'\in X_{i}\},
\end{equation}
for $i\in\{1,2\}$.
Moreover, we have
\begin{equation}\label{eq:tnfb}
\max_{\mathsf{X}'\in\mathbb{X}_{2}}
\Tr|\Gamma_{\mathsf{X}'}(\Lambda_{\mathcal{E}})|
=\frac{1}{D}.
\end{equation}
\end{lemma}
By Eq.~\eqref{eq:tnfb} of Lemma~\ref{lem:tnfb}, the upper and lower bounds in Eq.~\eqref{eq:mxtb} coincide.
The first equality in Eq.~\eqref{eq:opls} therefore holds, and the second equality follows from Eq.~\eqref{eq:dtmm}.
This completes the proof of Theorem~\ref{thm:dsac}.

\begin{proof}[Proof of Lemma~\ref{lem:tnfb}]
We first establish Eqs.~\eqref{eq:slfr} and \eqref{eq:tnfb} using the relations
\begin{subequations}\label{eq:arel}
\begin{align}
|\tilde{S}_{1}\cup\tilde{S}_{2}|
&\leqslant|\mathbb{K}_{m}|-(m-1),\label{eq:apib}\\
\Tr\left|\Gamma_{\mathsf{X}}\!\left(
\big[F_{d}\big]_{A_{k}^{(k')}A_{k'}^{(k)}}
\right)\right|
&=
\begin{cases}
d^{2}, & (k,k')\in\tilde{S}_{1}\cup\tilde{S}_{2},\\
d, & (k,k')\notin\tilde{S}_{1}\cup\tilde{S}_{2},
\end{cases}
\label{eq:apln}
\end{align}
\end{subequations}
which we prove below.
Here, Eq.~\eqref{eq:apln} holds for all $(k,k')\in\mathbb{K}_{m}$.

Equation~\eqref{eq:slfr} is derived as follows:
\begin{equation}\label{eq:appn}
\begin{split}
\Tr|\Gamma_{\mathsf{X}}(\Lambda_{\mathcal{E}})|
&=\frac{1}{D^{m}}\Tr|\Gamma_{\mathsf{X}}(\tilde{\mathcal{F}})|\\
&=\frac{1}{D^{m}}
\prod_{(k,k')\in\mathbb{K}_{m}}
\Tr\left|\Gamma_{\mathsf{X}}\!\left(
\big[F_{d}\big]_{A_{k}^{(k')}A_{k'}^{(k)}}
\right)\right|\\
&=\frac{1}{D^{m}}
(d^{2})^{|\tilde{S}_{1}\cup\tilde{S}_{2}|}\,
d^{|\mathbb{K}_{m}|-|\tilde{S}_{1}\cup\tilde{S}_{2}|}\\
&=\frac{1}{d^{|\mathbb{K}_{m}|-|\tilde{S}_{1}\cup\tilde{S}_{2}|}}\\
&=\frac{1}{D^{(|\mathbb{K}_{m}|-|\tilde{S}_{1}\cup\tilde{S}_{2}|)/(m-1)}},
\end{split}
\end{equation}
where the first equality follows from Lemma~\ref{lem:lefb}, the third from Eq.~\eqref{eq:apln}, the fourth from Eqs.~\eqref{eq:dtmm} and \eqref{eq:avkm}, and the last from Eq.~\eqref{eq:dtmm}.
The second equality in Eq.~\eqref{eq:appn} holds because the partial transpose acts separately on each tensor factor in Eq.~\eqref{eq:fbng} and the trace norm is multiplicative under tensor products.

To establish Eq.~\eqref{eq:tnfb}, we note that
\begin{equation}\label{eq:mppn}
\Tr|\Gamma_{\mathsf{X}}(\Lambda_{\mathcal{E}})|
=\frac{1}{D^{(|\mathbb{K}_{m}|-|\tilde{S}_{1}\cup\tilde{S}_{2}|)/(m-1)}}
\leqslant\frac{1}{D},
\end{equation}
where the equality follows from Eq.~\eqref{eq:appn} and the inequality from Inequality~\eqref{eq:apib}.
The upper bound in Eq.~\eqref{eq:mppn} holds for every bipartition because $\mathsf{X}\in\mathbb{X}_{2}$ was chosen arbitrarily in its derivation.

For the bipartition $\mathsf{X}=\{X_{1},X_{2}\}$ with
\begin{equation}\label{eq:xxse}
X_{1}=\{1\},~X_{2}=\{2,\ldots,m\},
\end{equation}
it follows from the definitions of $\tilde{S}_{1}$ and $\tilde{S}_{2}$ that
\begin{equation}\label{eq:sssc}
|\tilde{S}_{1}|=0,~
|\tilde{S}_{2}|=\binom{m-1}{2}=|\mathbb{K}_{m}|-(m-1).
\end{equation}
By Eq.~\eqref{eq:sssc}, this bipartition saturates the upper bound in Eq.~\eqref{eq:mppn}, which establishes Eq.~\eqref{eq:tnfb}.
\qedhere
\end{proof}
For the validity of Eq.~\eqref{eq:arel}, we have the following.
\begin{proof}[Proof of Inequality~\eqref{eq:apib}]
For the bipartition $\mathsf{X}=\{X_{1},X_{2}\}$ of $\mathbb{N}_{m}$, choosing one index from each block gives exactly $|X_{1}|\,|X_{2}|$ distinct pairs in $\mathbb{K}_{m}$.
By Eq.~\eqref{eq:apls}, the remaining pairs have both indices in the same block of $\mathsf{X}$ and form the set $\tilde{S}_{1}\cup\tilde{S}_{2}$.

By the definition of the bipartition $\mathsf{X}=\{X_{1},X_{2}\}$, we also have
\begin{subequations}\label{eq:xaup}
\begin{align}
X_{1}\cap X_{2}&=\varnothing,\label{eq:capx}\\
X_{1}\cup X_{2}&=\mathbb{N}_{m}.\label{eq:cupx}
\end{align}
\end{subequations}
Thus, we have
\begin{equation}\label{eq:apic}
\begin{split}
|\tilde{S}_{1}\cup\tilde{S}_{2}|
&=|\mathbb{K}_{m}|-|X_{1}|\,|X_{2}|\\
&=|\mathbb{K}_{m}|-(|X_{1}|-1)(|X_{2}|-1)\\
&\quad-(|X_{1}|+|X_{2}|)+1\\
&=|\mathbb{K}_{m}|-(|X_{1}|-1)(|X_{2}|-1)-m+1\\
&\leqslant|\mathbb{K}_{m}|-m+1,
\end{split}
\end{equation}
where the last equality follows from Eq.~\eqref{eq:xaup} and the inequality holds because both $X_{1}$ and $X_{2}$ are nonempty.
\qedhere
\end{proof}
\begin{proof}[Proof of Eq.~\eqref{eq:apln}]
For each $(k,k')\in\mathbb{K}_{m}$, Eq.~\eqref{eq:apls} implies that $(k,k')\in\tilde{S}_{1}\cup\tilde{S}_{2}$ if and only if $k$ and $k'$ belong to the same block of $\mathsf{X}$.
If $(k,k')\in\tilde{S}_{1}\cup\tilde{S}_{2}$, then $\Gamma_{\mathsf{X}}$ transposes either both qu$d$its of $A_{k}^{(k')}A_{k'}^{(k)}$ or neither, leaving the flip operator $F_{d}$ in Eq.~\eqref{eq:tdif} unchanged.
If $(k,k')\notin\tilde{S}_{1}\cup\tilde{S}_{2}$, then $\Gamma_{\mathsf{X}}$ transposes exactly one of the two qu$d$its.
Thus, we have
\begin{equation}\label{eq:aptf}
\Gamma_{\mathsf{X}}\!\left(
\big[F_{d}\big]_{A_{k}^{(k')}A_{k'}^{(k)}}
\right)
=
\begin{cases}
\big[F_{d}\big]_{A_{k}^{(k')}A_{k'}^{(k)}},
& (k,k')\in\tilde{S}_{1}\cup\tilde{S}_{2},\\
d\big[\Phi_{d}\big]_{A_{k}^{(k')}A_{k'}^{(k)}},
& (k,k')\notin\tilde{S}_{1}\cup\tilde{S}_{2},
\end{cases}
\end{equation}
for all $(k,k')\in\mathbb{K}_{m}$, where $\Phi_{d}$ is defined in Eq.~\eqref{eq:phi}.
Taking the trace norm of both sides of Eq.~\eqref{eq:aptf} gives Eq.~\eqref{eq:apln} because $F_{d}$ is unitary on a $d^{2}$-dimensional space and $\Phi_{d}$ has unit trace norm.
\qedhere
\end{proof}

\appsection{Construction of high-dimensional Werner state ensembles from low-dimensional Werner states}\label{app:wcst}
In this appendix, we present a method for constructing high-dimensional Werner state ensembles from a low-dimensional Werner state ensemble.
Specifically, we show how the two-qu$d_{0}$it Werner state ensemble $\mathcal{T}_{d_0}$ defined in Eq.~\eqref{eq:wset} can be used to construct the Werner state ensemble $\mathcal{T}_{d_0^L}$ for every positive integer $L$.

For each positive integer $L$, let us consider the situation of discriminating quantum sequences, each consisting of $L$ states independently prepared from the ensemble $\mathcal{T}_{d_{0}}=\{\mu_{0},\tau_{0};\mu_{1},\tau_{1}\}$.
Each such quantum sequence is prepared in $L$ steps.
In the $\ell$th step ($\ell=1,\ldots,L$), the state $\tau_{b_{\ell}}$ is prepared with probability $\mu_{b_{\ell}}$ for $b_{\ell}\in\{0,1\}$.
By independence, the quantum sequence
\begin{equation}\label{eq:quse}
(\tau_{b_{1}},\ldots,\tau_{b_{L}})
\end{equation}
is prepared with probability
\begin{equation}\label{eq:pdnu}
\mu_{b_{1}}\times\cdots\times\mu_{b_{L}}.
\end{equation}

The quantum sequence in Eq.~\eqref{eq:quse} and its probability in Eq.~\eqref{eq:pdnu} can be written, respectively, as
\begin{equation}\label{eq:tpsp}
\tau_{\vec{b}}=\bigotimes_{\ell=1}^{L}\tau_{b_{\ell}},~
\mu_{\vec{b}}=\prod_{\ell=1}^{L}\mu_{b_{\ell}}
\end{equation}
where
\begin{equation}\label{eq:vsdf}
\vec{b}=(b_{1},\ldots,b_{L})\in\{0,1\}^{L}.
\end{equation}
These quantum sequences and their probabilities form the \emph{quantum sequence ensemble}
\begin{equation}\label{eq:tdzl}
\mathcal{T}_{d_{0}}^{\otimes L}=\{\mu_{\vec{b}},\tau_{\vec{b}}\}_{\vec{b}\in\{0,1\}^{L}}.
\end{equation}

Now, let us consider the situation of identifying the parity $\omega_{2}(\vec{b})$ for a quantum sequence $\tau_{\vec{b}}$ prepared from the ensemble $\mathcal{T}_{d_{0}}^{\otimes L}$ in Eq.~\eqref{eq:tdzl}.
Here, $\omega_2$ denotes the parity function defined in Eq.~\eqref{eq:bity}, and $\omega_2(\vec{b})$ is the parity of the bit string $\vec{b}$ in Eq.~\eqref{eq:vsdf}, that is,
\begin{equation}\label{eq:wcpa}
\omega_{2}(\vec{b})=b_{1}\oplus\cdots\oplus b_{L}\in\{0,1\},
\end{equation}
where $\oplus$ denotes addition modulo $2$.
This situation is equivalent to identifying the prepared state from the two-state ensemble
\begin{equation}\label{eq:wcpe}
\mathcal{T}_{d_{0}}^{(L)}=\{\mu_{0}^{(L)},\tau_{0}^{(L)};\mu_{1}^{(L)},\tau_{1}^{(L)}\},
\end{equation}
which is obtained by grouping the $2^L$ quantum sequences $\tau_{\vec{b}}$ of $\mathcal{T}_{d_0}^{\otimes L}$ into two classes according to the parity $\omega_2(\vec{b})$.
Explicitly,
\begin{equation}\label{eq:wcgr}
\mu_{i}^{(L)}={\hskip -2mm}\sum_{\substack{\vec{b}\in\{0,1\}^{L}\\\omega_{2}(\vec{b})=i}}{\hskip -2mm}\mu_{\vec{b}},~~
\tau_{i}^{(L)}=\frac{1}{\mu_{i}^{(L)}}{\hskip -2mm}\sum_{\substack{\vec{b}\in\{0,1\}^{L}\\\omega_{2}(\vec{b})=i}}{\hskip -2mm}\mu_{\vec{b}}\tau_{\vec{b}},~~i\in\{0,1\}.
\end{equation}

From Eqs.~\eqref{eq:tpsp} and \eqref{eq:wcgr}, we have
\begin{equation}\label{eq:wcsu}
\begin{split}
\mu_{0}^{(L)}\tau_{0}^{(L)}+\mu_{1}^{(L)}\tau_{1}^{(L)}
&=(\mu_{0}\tau_{0}+\mu_{1}\tau_{1})^{\otimes L}
=\frac{I_{d_{0}}^{\otimes L}}{d_{0}^{2L}}=\frac{I_{d_{0}^{L}}}{(d_{0}^{L})^{2}},\\
\mu_{0}^{(L)}\tau_{0}^{(L)}-\mu_{1}^{(L)}\tau_{1}^{(L)}
&=(\mu_{0}\tau_{0}-\mu_{1}\tau_{1})^{\otimes L}
=\frac{F_{d_{0}}^{\otimes L}}{d_{0}^{2L}}=\frac{F_{d_{0}^{L}}}{(d_{0}^{L})^{2}},
\end{split}
\end{equation}
where the second equalities follow from Eq.~\eqref{eq:qdws}, and the last equalities follow from $I_{d_0}^{\otimes L}=I_{d_0^L}$ and $F_{d_0}^{\otimes L}=F_{d_0^L}$ after grouping the first and second subsystems of all $L$ pairs separately.
Since
\begin{equation}\label{eq:tifd}
\Tr I_{d_0^L}=d_0^{2L},\quad \Tr F_{d_0^L}=d_0^L,
\end{equation}
it follows from Eq.~\eqref{eq:wcsu} that
\begin{equation}\label{eq:wcfi}
\begin{split}
\mu_{0}^{(L)}=\frac{1}{2}+\frac{1}{2d_{0}^{L}},&~
\tau_{0}^{(L)}=\frac{I_{d_{0}^{L}}+F_{d_{0}^{L}}}{(d_{0}^{L})^{2}+d_{0}^{L}},\\
\mu_{1}^{(L)}=\frac{1}{2}-\frac{1}{2d_{0}^{L}},&~
\tau_{1}^{(L)}=\frac{I_{d_{0}^{L}}-F_{d_{0}^{L}}}{(d_{0}^{L})^{2}-d_{0}^{L}}.
\end{split}
\end{equation}
Thus, the ensemble $\mathcal{T}_{d_0}^{(L)}$ in Eq.~\eqref{eq:wcpe} is exactly the ensemble $\mathcal{T}_{d_0^L}$ defined in Eq.~\eqref{eq:wset}.
In other words, by fixing a small $d_0$ and increasing the sequence length $L$, we can construct the high-dimensional Werner state ensemble $\mathcal{T}_{d_{0}^{L}}$ from independently prepared states of the low-dimensional Werner state ensemble $\mathcal{T}_{d_0}$.

\appsection{Distinctness of state ensembles in two data-hiding schemes}\label{app:dist}
In this appendix, we compare the two data-hiding schemes presented in Secs.~\ref{ssec:dsrc} and \ref{ssec:dsac} for $m\geqslant 4$ players under the assumption that the quantum system held by each player has the same local dimension $D$ in both schemes.
We show that their respective state ensembles defined in Eqs.~\eqref{eq:encc} and \eqref{eq:encd} are distinct.

Throughout this appendix, we use $\mathcal{E}_{\rm R}$ and $\mathcal{E}_{\rm A}$ to distinguish the two ensembles defined in Eqs.~\eqref{eq:encc} and \eqref{eq:encd}, respectively, both of which are denoted by $\mathcal{E}$ in the main text.
For the two-qu$d$it Werner state ensemble $\mathcal{T}_{d}$ defined in Eq.~\eqref{eq:wset}, we denote the values of $d$ used in the ring and all-to-all networks by $d_{\rm R}$ and $d_{\rm A}$, respectively.
By Eqs.~\eqref{eq:dtpw} and \eqref{eq:dtmm}, the common local dimension $D$ satisfies
\begin{equation}\label{eq:commonD}
D=d_{\rm R}^{2}=d_{\rm A}^{m-1}.
\end{equation}

To establish that $\mathcal{E}_{\rm R}$ and $\mathcal{E}_{\rm A}$ are distinct, it suffices to show that
\begin{equation}\label{eq:tnne}
\Tr|\Gamma_{\mathsf{X}}(\Lambda_{\mathcal{E}_{\rm R}})|
>
\Tr|\Gamma_{\mathsf{X}}(\Lambda_{\mathcal{E}_{\rm A}})|
\end{equation}
for some bipartition $\mathsf{X}\in\mathbb{X}_{2}$, where $\Lambda_{\mathcal{E}_{\rm R}}$ and $\Lambda_{\mathcal{E}_{\rm A}}$ are the operators defined in Eq.~\eqref{eq:lame} for $\mathcal{E}_{\rm R}$ and $\mathcal{E}_{\rm A}$, respectively.
Indeed, if $\mathcal{E}_{\rm R}$ and $\mathcal{E}_{\rm A}$ are identical, the corresponding operators coincide up to an overall sign because interchanging the labels of the two states reverses the sign of the operator in Eq.~\eqref{eq:lame}.
Consequently, the trace norms of their partial transposes are equal for every bipartition.

For the bipartition $\mathsf{X}=\{X_{1},X_{2}\}$ with
\begin{equation}\label{eq:adjcut}
X_{1}=\{1,2\},~X_{2}=\{3,\ldots,m\},
\end{equation}
the sets $S_{1}$ and $S_{2}$ defined in Eq.~\eqref{eq:inxs} of Lemma~\ref{lem:tnfo} are given by
\begin{equation}\label{eq:srng}
S_{1}=\{1\},~S_{2}=\{3,\ldots,m-1\}.
\end{equation}
Equation~\eqref{eq:srng} implies that
\begin{equation}\label{eq:srsm}
|S_{1}|+|S_{2}|=m-2.
\end{equation}
Substituting Eq.~\eqref{eq:srsm} into Eq.~\eqref{eq:flfr} of Lemma~\ref{lem:tnfo} gives
\begin{equation}\label{eq:adjring}
\Tr|\Gamma_{\mathsf{X}}(\Lambda_{\mathcal{E}_{\rm R}})|
=\frac{1}{D}.
\end{equation}

For the bipartition in Eq.~\eqref{eq:adjcut}, the sets $\tilde{S}_{1}$ and $\tilde{S}_{2}$ defined in Eq.~\eqref{eq:apls} of Lemma~\ref{lem:tnfb} are given by
\begin{equation}\label{eq:sall}
\tilde{S}_{1}=\{(1,2)\},~
\tilde{S}_{2}=\{(k,k')\in\mathbb{K}_{m}\mid 3\leqslant k<k'\leqslant m\}.
\end{equation}
Equation~\eqref{eq:sall} implies that
\begin{equation}\label{eq:adjcount}
|\mathbb{K}_{m}|-|\tilde{S}_{1}\cup\tilde{S}_{2}|
=\binom{m}{2}-1-\binom{m-2}{2}=2(m-2).
\end{equation}
Substituting Eq.~\eqref{eq:adjcount} into Eq.~\eqref{eq:slfr} of Lemma~\ref{lem:tnfb} gives
\begin{equation}\label{eq:adjall}
\Tr|\Gamma_{\mathsf{X}}(\Lambda_{\mathcal{E}_{\rm A}})|
=\frac{1}{D^{2(m-2)/(m-1)}}<\frac{1}{D},
\end{equation}
where the inequality holds because $2(m-2)>m-1$ for $m\geqslant 4$.

Equations~\eqref{eq:adjring} and \eqref{eq:adjall} establish Inequality~\eqref{eq:tnne}, thereby proving that $\mathcal{E}_{\rm R}\neq\mathcal{E}_{\rm A}$.


\begin{thebibliography}{99}
\bibitem{pptp}
For any bipartition, the eigenvalues of a partially transposed operator are independent of local orthonormal bases and of which block is transposed. For definiteness, we take the partial transpose in the standard basis on the block containing the first subsystem.
\end{thebibliography}
\end{document}